\documentclass[conference]{IEEEtran}
\IEEEoverridecommandlockouts

\usepackage{cite}
\usepackage{amsmath,amssymb,amsfonts}
\usepackage{bm}
\usepackage{graphicx}
\usepackage{textcomp}
\usepackage{xcolor}
\usepackage{subcaption}
\usepackage{algorithm}
\usepackage{algpseudocode}
\usepackage{comment}
\usepackage{caption}
\usepackage[
    bookmarks=false,
    draft
]{hyperref}
\def\BibTeX{{\rm B\kern-.05em{\sc i\kern-.025em b}\kern-.08em
    T\kern-.1667em\lower.7ex\hbox{E}\kern-.125emX}}
\def\imaginary{\mathsf{j}} 

\begin{document}

\title{Joint Antenna Selection and Codebook Design for Movable Antenna Arrays}
\author{
\IEEEauthorblockN{
Amna Irshad\IEEEauthorrefmark{1},
Luca Antonelli\IEEEauthorrefmark{2}\IEEEauthorrefmark{1},
Vitaly Petrov\IEEEauthorrefmark{1},
Luca Sanguinetti\IEEEauthorrefmark{2},
and Emil Bj{\"o}rnson\IEEEauthorrefmark{1}
}

\IEEEauthorblockA{\IEEEauthorrefmark{1}
Department of Communication Systems,
KTH Royal Institute of Technology, 11428 Stockholm, Sweden \\
}%
\IEEEauthorblockA{\IEEEauthorrefmark{2}
Dipartimento di Ingegneria dell'Informazione,
University of Pisa, 56126 Pisa, Italy\\
}
\thanks{The work was supported by Grant 2022-04222, Swedish Research Council.}
}

\maketitle

\begin{abstract}
The increasing demand for high data rates in wireless networks has driven the adoption of large-aperture antenna arrays to use many spatial degrees of freedom for multi-user multiplexing. While most deployments assume uniform half-wavelength-spaced geometries, non-uniform layouts, including sparse and irregular configurations, offer greater flexibility in shaping coverage and mitigating inter-user interference. However, their performance is fundamentally limited by the accuracy of channel state information, which in practice is often obtained via low-complexity codebook-based beamforming rather than full channel estimation.
This introduces a key coupling: antenna placement influences channel estimation quality through the codebook, while codebook effectiveness depends on array geometry. In this work, we explicitly study this interaction. Antenna positions are optimized using hierarchical coordinate-descent search over a spatial grid, while channel estimation is performed via uplink pilots and beam selection, followed by regularized zero-forcing precoding. We consider both conventional DFT-based codebooks and geometry-aware steering codebooks. Results show that geometry-aware codebooks significantly outperform DFT-based codebooks as the optimized array departs from a uniform structure, with the performance gap widening for highly non-uniform layouts. This indicates that antenna placement and CSI acquisition should be designed jointly in future systems rather than using fixed, geometry-agnostic codebooks.
\end{abstract}


\section{Introduction}
The rapid growth of bandwidth-intensive applications such as extended reality, ultra-high-definition video streaming, and massive machine-type communications continues to push wireless networks toward ever higher spectral efficiency and reliability. Multiple-input multiple-output (MIMO) technology has been the primary enabler of these gains by exploiting spatial diversity through multi-antenna transmission~\cite{Marzetta2010a}. However, conventional fixed-position antenna arrays are fundamentally limited by their static geometry~\cite{Bjornson2019c}. Once deployed, the physical antenna layout cannot adapt to changing propagation conditions, leaving beamforming as the only means of spatial adaptation. In environments with strong spatial correlation, blockage, or unfavorable user locations, a fixed array may fail to fully exploit the available spatial degrees of freedom, thereby limiting the achievable communication performance.

To overcome this limitation, movable antenna (MA) systems have recently emerged as a promising paradigm that introduces a new degree of freedom by allowing antenna elements to change their physical locations~\cite{fluid21,movgeneral}. By dynamically adapting the array geometry to the propagation environment, MA systems can improve channel conditions~\cite{xiao2023multiuser}, enhance beamforming capability~\cite{beam23}, and increase system throughput beyond what is achievable with conventional fixed arrays. Motivated by these advantages, a growing body of work has investigated antenna position optimization for MA systems~\cite{antenna24}. Related concepts include fluid antenna systems~\cite{wong2020performance}, which achieve antenna reconfigurability via port or position selection using liquid-based or reconfigurable-pixel antenna implementations~\cite{REMAA25}. Although implemented differently, both FAS and MA systems exploit adaptive antenna locations to enhance communication performance. By contrast, reconfigurable metasurfaces~\cite{irs2} improve wireless propagation by electronically tuning passive reflecting elements rather than relocating radiating antennas.

Other work has focused on simply selecting a good subset of antenna positions from a set of candidates, rather than continuously moving antennas, using search methods that are much faster than checking every possible combination~\cite{Antennasel2004,Sanayei2004}. Separately, there is a large body of work on codebook-based beamforming, in which instead of estimating the full channel, the receiver just picks the best match from a predefined list of beam directions. This is the standard way to reduce feedback and pilot overhead in MIMO systems, and the DFT codebook, designed for a regular, evenly spaced array, is the most common choice~\cite{DFT2006}. Some later designs adapt the codebook to better suit sparse or irregular arrays~\cite{codebook2014}. In both of these lines of work, though, the antenna layout itself is always assumed to be fixed ahead of time.

However, most existing MA studies assume continuously movable antennas and perfect channel state information (CSI), both of which are impractical. In reality, antenna movement is constrained by hardware limitations, while each geometry update changes the wireless channel and necessitates CSI reacquisition. Compressed sensing-based frameworks have been proposed to exploit channel sparsity across candidate antenna positions~\cite{Comp23,xiao2024framework}, but they primarily focus on channel estimation for a fixed antenna configuration rather than its interaction with antenna position optimization. Consequently, once antenna geometry itself becomes an optimization variable, DFT-based codebooks become increasingly mismatched as the resulting layout departs from a regular grid.
This coupling between antenna geometry optimization and codebook-based CSI acquisition has not been systematically investigated. To address this gap, this paper jointly considers discrete antenna position optimization and pilot-based codebook CSI acquisition, and proposes a geometry-aware steering codebook that remains matched to the optimized array geometry. We consider a discrete movable antenna (MA) architecture, where antenna elements are selected from a finite candidate grid rather than continuously repositioned, and make the following contributions:
\begin{itemize}
\item Standard DFT codebooks are constructed for fixed, uniformly spaced antenna arrays and are therefore naturally matched to regular geometries. Although such codebooks can still be applied to arbitrary antenna layouts, their predefined steering vectors are generally mismatched with the spatial response of an irregular, optimized array, which can degrade channel reconstruction accuracy. To address this mismatch, we design a geometry-aware steering vector codebook constructed directly from the selected antenna coordinates, so that the codebook remains matched to the resulting MA geometry.

\item We develop a hierarchical coordinate-descent search over the discrete candidate grid that reduces the antenna selection complexity from combinatorial (exhaustive search) to polynomial in the grid size, making practical-scale MA optimization tractable.

\item We formulate the discrete antenna geometry optimization problem under practical codebook-based CSI acquisition and benchmark it against a perfect CSI (no codebook) upper bound. Monte Carlo simulations show that the CSI acquisition method not only affects achievable sum rate but also shapes the resulting optimized antenna geometry itself, quantified via an antenna displacement analysis relative to a fixed reference array.

\end{itemize}

\section{System Model}

\begin{figure}[t!]
\centering
{\includegraphics[width=0.505\textwidth]{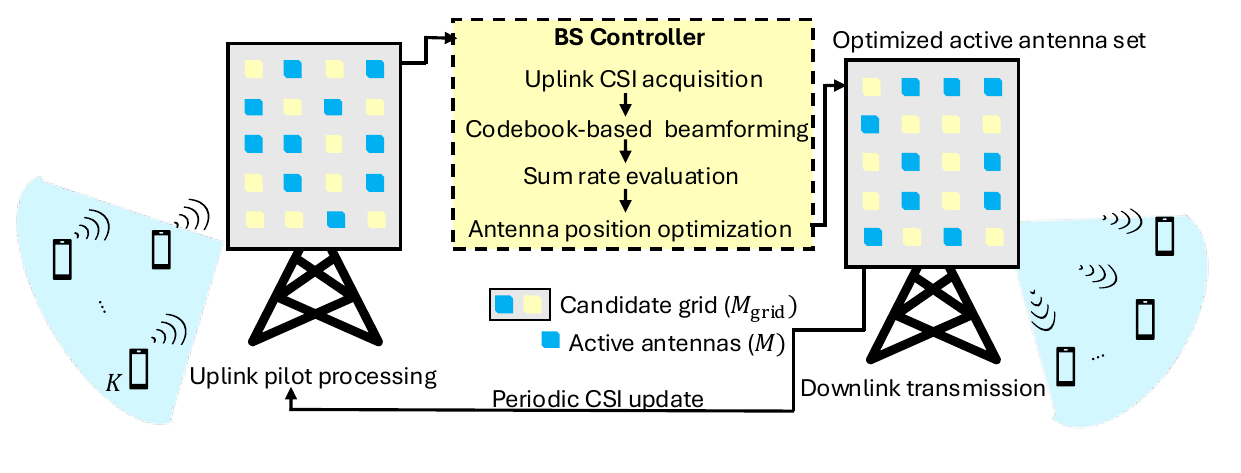}}
\caption{System model with BS serving $K$ users.}\label{fig:system}
\vspace{-4mm}
\end{figure}

We consider a downlink multi-user system operating at the carrier frequency $f_c$, where a base station (BS) equipped with movable antennas serves $K$ single-antenna users in a line-of-sight (LoS) propagation environment. The BS employs a discrete movable antenna architecture, in which antenna elements are selected from a predefined spatial candidate grid rather than continuously repositioned. This model addresses practical hardware constraints while enabling adaptive array geometry optimization, as shown in Fig.~\ref{fig:system}.
Let $\mathcal{A}_{\mathrm{grid}}=\left\{\tilde{\mathbf a}_1,\tilde{\mathbf a}_2,\ldots,\tilde{\mathbf{a}}_{M_{\mathrm{grid}}}\right\}\subset \mathbb{R}^3$ denote the set of candidate BS antenna positions, where $M_{\mathrm{grid}}$ is the total number of feasible locations. The BS activates $M$ antennas from this candidate set. Let
\begin{equation}
\mathcal{I}=\{i_1,\ldots,i_M\}
\end{equation}
denote the selected antenna index set, where all indices are distinct and satisfy $i_m \in \{1,\ldots,M_{\mathrm{grid}}\}$. The resulting active BS antenna positions are defined as $\mathbf a_m =\tilde{\mathbf a}_{i_m}$, for $m=1,\ldots,M$. The resulting BS antenna coordinate matrix is $\mathbf A =[\mathbf a_1,\ldots,\mathbf a_M]\in \mathbb R^{3\times M}$. The system serves $K$ single-antenna users whose positions are represented by the matrix $\mathbf{B}=[\mathbf{b}_1,\ldots,\mathbf{b}_K]\in\mathbb{R}^{3\times K}$. Assuming free-space LoS propagation, the channel coefficient between $m$-th BS antenna and $k$-th user is modeled as $ h_{k,m}=\sqrt{\beta_{k,m}}e^{-\imaginary\frac{2\pi}{\lambda}d_{k,m}}$, where the propagation distance is $d_{k,m}=\|\mathbf{b}_k-\mathbf{a}_m\|$, and the free-space path loss is $ \beta_{k,m}=\left(\frac{\lambda}{4\pi d_{k,m}}\right)^2.$ The resulting downlink channel matrix is $\mathbf{H}
\in\mathbb{C}^{K\times M}$,
with entries $[\mathbf{H}]_{k,m}=h_{k,m}$.

\subsection{Pilot-Based Channel Acquisition}

Most existing studies on MAs assume perfect CSI at the transmitter. However, acquiring accurate CSI becomes significantly more difficult in MA systems since the channel realization changes whenever antenna positions are modified. Frequent channel estimation may therefore introduce substantial signaling overhead, particularly when very many candidate antenna locations are considered.

We consider uplink pilot-based channel estimation under TDD reciprocity. Let $\mathbf{S}_p \in \mathbb{C}^{K\times \tau_p}
$ denote the pilot matrix with pilot length $\tau_p \geq K$. Orthogonal pilot signaling is assumed such that $\mathbf{S}_p\mathbf{S}_p^H=\tau_p\mathbf{I}_K$. Using the uplink pilot transmit power $P_{\mathrm{ul}}$, the received pilot signal at the BS becomes
\begin{equation}
\mathbf{Y}_{\mathrm{ul}}=\sqrt{P_{\mathrm{ul}}}\mathbf{H}_{\mathrm{ul}}\mathbf{S}_p+\mathbf{N},
\end{equation}
where $\mathbf{H}_{\mathrm{ul}}=\mathbf{H}_{\mathrm{dl}}^T=\mathbf{H}^T$, and $\mathbf{N}\in \mathbb{C}^{M\times \tau_p} $ containing i.i.d noise entries distributed as $\mathcal{CN}(0,\sigma_n^2)$, with $\sigma_n^2$ denoting the noise power.
Correlating the received signal with the known pilot sequence and normalizing by the pilot amplitude and length, the least-squares channel estimate is $\mathbf{Z}=\frac{\mathbf{Y}_{\mathrm{ul}}\mathbf{S}_p^H}{\tau_p\sqrt{P_{\mathrm{ul}}}},$ 
where the $k$-th column $\mathbf{z}_k$ provides a noisy observation of the uplink channel of $k$-th user~\cite{Bjornson2017}. The LS estimate ignores the channel structure and is noisy at low SNR. Since the LoS channel is well approximated by a single steering vector, a codebook of steering vectors can act as a structured denoiser: projecting $\mathbf{z}_k$ onto it and keeping the best-matching codeword suppresses noise outside the dominant direction.

\section{Codebook-Based CSI Acquisition} 
The codebook serves to denoise the LS estimate rather than to maximize beamforming gain, and different codebook designs lead to different CSI reconstruction accuracies, which in turn affect the movable antenna optimization. The BS therefore employs a predefined beamforming codebook
\begin{equation}
\mathcal{W}=\{\mathbf{w}_1,\ldots,\mathbf{w}_{G^2}\},
\end{equation}
where $G$ denotes the number of beams per axis ($G^2$ codewords in total). For the $k$-th user, the BS computes the beam projection metric $\eta_{g,k}=\left|\mathbf{w}_g^H\mathbf{z}_k\right|^2$. The dominant beam index is selected according to $g_k^\star=\arg\max_{g\in\{1,\cdots,G^2\}}\eta_{g,k}$. The estimated channel matrix is therefore 

\begin{equation}\label{eq:hhat}
\hat{\mathbf h}_k=(\mathbf w_{g_k^\star}^H\mathbf z_k)\,\mathbf w_{g_k^\star},\qquad
\hat{\mathbf H}=[\hat{\mathbf h}_1,\ldots,\hat{\mathbf h}_K]^T.
\end{equation}
\subsection{DFT Codebook} 
The candidate grid $\mathcal{A}_{\mathrm{grid}}$ is a uniform planar grid, and every optimized array is a subset of its points. A DFT codebook defined on the full grid is therefore a natural baseline: it is the standard choice for uniform arrays, it is simple to implement, and it has an orthogonal beam structure. Any active array can inherit it by keeping only the rows that correspond to its selected antennas. The price is that, once rows are removed, the beams remain on the fixed DFT angular grid and the resulting codewords are no longer orthogonal, so they may suffer from beam mismatch for non-uniform
selections. 

Concretely, a DFT-based beamforming codebook for the full grid is constructed as the Kronecker product of horizontal and vertical steering dictionaries as
\begin{equation} \mathbf{W}_{\mathrm{full}} = \mathbf{F}_x\otimes\mathbf{F}_y \in\mathbb{C}^{M_{\mathrm{grid}}\times G^2},
\end{equation} 
where $\mathbf{F}_x$, $\mathbf{F}_y\in\mathbb{C}^{\sqrt{M_{\mathrm{grid}}}\times G}$ denote the sampled DFT steering matrices corresponding to the horizontal and vertical spatial domains, respectively. 
For a selected antenna index subset $\mathcal{I}$, the effective codebook is obtained by extracting the rows of $\mathbf{W}_{\mathrm{full}}$ corresponding to the activated antenna locations: 
\begin{equation} \mathbf{W} = \mathbf{T}_{\mathcal{I}} \mathbf{W}_{\mathrm{full}} \in\mathbb{C}^{M\times G^2}, 
\end{equation} 
where $\mathbf{T}_{\mathcal{I}}$ denotes the antenna selection/transformation matrix associated with the chosen movable antenna configuration. The codebook matrix is represented as $\mathbf W=
[\mathbf w_1,\ldots,\mathbf w_{G^2}]$. Finally, all codebook vectors are normalized to unit norm.

\subsection{Geometry-Aware Steering Codebook}

For arbitrary MA geometries, the DFT codebook is only partially matched to the physical array: row selection preserves the correct phases at the active grid positions, but the beams remain on the fixed angular grid, which limits the angular resolution of the reconstructed channel. Therefore, we construct a geometry-aware steering-vector codebook directly from the selected antenna coordinates. Let $\mathbf A=[\mathbf a_1,\ldots,\mathbf a_M]$ denote the selected antenna positions. For every sampled spatial direction $(u,v)$, a steering vector is defined as
\begin{align*}
    \mathbf {w}(u,v)=\frac{1}{\sqrt{M}}
    \begin{bmatrix}e^{-\imaginary\frac{2\pi}{\lambda}(ua_{y,1}+va_{z,1})}  \\  \vdots\\ e^{-\imaginary\frac{2\pi}{\lambda}(ua_{y,M}+va_{z,M})} 
    \end{bmatrix},
\end{align*}
where $a_{y,m}$ and $a_{z,m}$ denote the $y$- and $z$-coordinates of the $m$-th antenna.
Sampling the spatial frequency plane produces the codebook $\mathcal{W}=\{\mathbf{w}_1,\ldots,\mathbf{w}_{G^2}\}$. Unlike DFT codebooks, whose beam patterns are derived from a virtual UPA, the proposed codebook explicitly incorporates the actual movable antenna geometry. Consequently, the codebook remains matched to irregular antenna layouts, leading to more accurate channel reconstruction and improved downlink precoding performance.

\section{Downlink Precoding and Sum Rate}

Using the estimated channel matrix $\hat{\mathbf H}$ in~\eqref{eq:hhat}, obtained with a codebook $\mathcal W$ of choice (DFT or geometry-aware), the BS employs regularized zero-forcing (RZF) precoding: $\mathbf{V}_{\mathrm{RZF}}=\hat{\mathbf{H}}^H\left(\hat{\mathbf{H}}\hat{\mathbf{H}}^H+\alpha\mathbf{I}_K\right)^{-1}$, where $\alpha=\frac{K\sigma_n^2}{P}$ is the regularization parameter. To satisfy the transmit power constraint while allocating equal power to each user stream, every precoding vector is first normalized to unit norm: $\tilde{\mathbf{v}}_k=\frac{\mathbf{v}_k}{{\| \mathbf{v}_k \|}_2}, k=1,2,\ldots,K$, where $\mathbf v_k$ denotes the $k$-th column of $\mathbf V_{\rm RZF}$. The normalized downlink precoder is then $\mathbf{V}=\sqrt{\frac{P}{K}}[\tilde{\mathbf{v}}_1,\cdots,\tilde{\mathbf{v}}_K]$, which allocates equal transmit power $P/K$ to every user while satisfying the total BS transmit power constraint.
Using the true channel $\mathbf{H}$ for performance evaluation, the effective downlink channel is
$\mathbf{H}_{\mathrm{eff}}=\mathbf{H}\mathbf{V}$. The estimated channel is used solely for precoder design, whereas the achievable rate is evaluated with the true channel to isolate the performance degradation caused by CSI acquisition errors. Thus, the SINR of the $k$-th user is given by
\begin{equation}
\mathrm{SINR}_k=\frac{
|[\mathbf{H}_{\mathrm{eff}}]_{k,k}|^2
}{\sum_{i\neq k}|[\mathbf{H}_{\mathrm{eff}}]_{k,i}|^2+
\sigma_n^2}.
\end{equation}

The ergodic achievable downlink sum rate is
\begin{equation}
R_{\mathrm{sum}}=\mathbb{E}\left\{\sum_{k=1}^{K}\log_2\left(
1+\mathrm{SINR}_k\right)\right\},
\end{equation} 
where the expectation is evaluated by Monte Carlo methods.

\section{Discrete Antenna Geometry Optimization}
Since antenna locations jointly determine both the propagation channel and the quality of the estimated CSI, the antenna placement and downlink performance are tightly coupled.
The MA optimization problem is formulated as

\begin{align}
\underset{\mathcal{I}\subseteq{\{1,2,\ldots, M_{\mathrm{grid}}}\}}{\mathrm{maximize}} & R_{\mathrm{sum}}(\mathcal I)  \\
\text{subject to} \quad & |\mathcal{I}|=M ,
\end{align}
where the objective is to determine the optimal antenna subset selected from the candidate grid. 

Since the antenna selection problem is combinatorial, several metaheuristic algorithms, such as PSO and genetic algorithms, could be employed. In this work, we adopt a hierarchical greedy coordinate-descent strategy, which provides a low-complexity deterministic alternative to population-based metaheuristic algorithms. The algorithm iteratively updates one antenna location while holding the remaining antenna positions fixed, using a hierarchical coarse-to-fine search over the candidate grid. In addition to the practical pilot-based codebook CSI framework, an ideal perfect CSI benchmark is also considered to establish a theoretical upper performance bound for movable antenna systems. The complete antenna placement procedure is summarized in Algorithm~\ref{alg:pso_cb}.

\begin{algorithm}[h!]
\small
\caption{Hierarchical antenna optimization}
\label{alg:pso_cb}
\begin{algorithmic}[1]

\Require Candidate grid $\mathcal{A}_{\rm grid}$, initial array
$\mathbf{A}^{(0)}$ with index set $\mathcal{I}^{(0)}$, user positions $\mathbf{B}$,
number of outer noise repetitions $R_{\rm avg}$

\Ensure Optimized array $\mathbf{A}^{\rm opt}$, index set $\mathcal{I}^{\rm opt}$,
mean achieved rate $\bar R$

\Function{EvalRate}{$\mathbf A$, $\hat{\mathbf H}_{\rm train}$, $\hat{\mathbf H}_{\rm test}$}
    \State Slice $\hat{\mathbf H}_{\rm train}(\mathbf A)$, $\hat{\mathbf H}_{\rm test}(\mathbf A)$ at the antenna
    positions of $\mathbf A$
    \State Obtain codebook $\mathbf W(\mathbf A)$ (fixed: rows of the global codebook;
    adaptive: rebuilt from $\mathbf A$'s geometry)
    \State Project $\hat{\mathbf H}_{\rm train}(\mathbf A)$ onto $\mathbf W(\mathbf A)$ to get
    $\hat{\mathbf H}_{\rm proj}$
    \State Design RZF precoder $\mathbf V$ from $\hat{\mathbf H}_{\rm proj}$
    \State \Return rate $R_{\rm cv}$ computed from
    $\hat{\mathbf H}_{\rm test}(\mathbf A)$ and $\mathbf V$
\EndFunction

\For{$r=1,\ldots,R_{\rm avg}$}
    \State Draw two independent pilot-noise realizations and form
    $\hat{\mathbf H}_{\rm train}^{(r)}$, $\hat{\mathbf H}_{\rm test}^{(r)}$ over the full candidate grid

    \State $\mathcal{I}\gets\mathcal{I}^{(0)}$, $\mathbf{A}\gets\mathbf{A}^{(0)}$
    \State $R_{\rm old}\gets\Call{EvalRate}{\mathbf{A},\hat{\mathbf H}_{\rm train}^{(r)},\hat{\mathbf H}_{\rm test}^{(r)}}$

    \For{$p=1,\ldots,N_{\rm pass}$}
        \For{$m=1,\ldots,M$}
            \State Fix all antennas except $m$; find feasible candidate
            locations in $\mathcal A_{\rm grid}$

            \State $R_{\rm best}\gets-\infty$
            \ForAll{coarse candidates $c$}
                \State Place antenna $m$ at $c$ to form $\mathbf A_{\rm test}$
                \State $R_c\gets\Call{EvalRate}{\mathbf A_{\rm test},
                \hat{\mathbf H}_{\rm train}^{(r)},\hat{\mathbf H}_{\rm test}^{(r)}}$
                \If{$R_c>R_{\rm best}$}
                    \State $R_{\rm best}\gets R_c$, $i_{\rm coarse}\gets c$
                \EndIf
            \EndFor

            \State $R_{\rm best}\gets-\infty$
            \ForAll{local candidates $c$ around $i_{\rm coarse}$}
                \State Place antenna $m$ at $c$ to form $\mathbf A_{\rm test}$
                \State $R_c\gets\Call{EvalRate}{\mathbf A_{\rm test},
                \hat{\mathbf H}_{\rm train}^{(r)},\hat{\mathbf H}_{\rm test}^{(r)}}$
                \If{$R_c>R_{\rm best}$}
                    \State $R_{\rm best}\gets R_c$, $i_{\rm local}\gets c$
                \EndIf
            \EndFor

            \State Update antenna $m$ to grid location $i_{\rm local}$
        \EndFor
        \State $R_{\rm new}\gets\Call{EvalRate}{\mathbf{A},\hat{\mathbf H}_{\rm train}^{(r)},\hat{\mathbf H}_{\rm test}^{(r)}}$
        \If{$|R_{\rm new}-R_{\rm old}|<\epsilon$}
            \State \textbf{break}
        \EndIf
        \State $R_{\rm old}\gets R_{\rm new}$
    \EndFor

    \State $\mathcal I^{(r)}\gets \mathcal I$, $\mathbf A^{(r)}\gets\mathbf A$
    \State Build final projected channel $\hat{\mathbf H}_{\rm final}^{(r)}$ from
    $\hat{\mathbf H}_{\rm train}^{(r)}$ and design final precoder $\mathbf V^{(r)}$
    \State $R_{\rm true}^{(r)}\gets$ achieved rate of $\mathbf V^{(r)}$ evaluated
    against the TRUE channel $\mathbf H$ at $\mathcal I^{(r)}$
\EndFor

\State \Return $\mathbf A^{\rm opt}\gets\mathbf A^{(R_{\rm avg})}$,
$\mathcal I^{\rm opt}\gets\mathcal I^{(R_{\rm avg})}$,
$\bar R\gets\frac{1}{R_{\rm avg}}\sum_{r=1}^{R_{\rm avg}}R_{\rm true}^{(r)}$

\end{algorithmic}
\end{algorithm}

For $N_c$ coarse candidates, $N_l$ local candidates, and $N_{\mathrm{pass}}$ coordinate-descent iterations, one full hierarchical search evaluates $MN_{\mathrm{pass}}\left(N_c+N_l\right)$ candidate configurations. Assuming the codebook $\mathcal W$ is generated once and reused, each candidate evaluation involves pilot-based CSI acquisition, RZF precoding, and achievable rate computation. The corresponding complexity is dominated by the channel estimation and precoding operations, given by $C_{\mathrm{eval}}=O({G^2}MK+MK^2+K^3)$, where the three terms correspond to codebook-based CSI acquisition, channel processing, and RZF computation, respectively. Therefore, the per-repetition search cost is $O\left(MN_{\mathrm{pass}}(N_c+N_l)C_{\mathrm{eval}}\right)$ and the total cost over $R_{\mathrm{avg}}$ independent outer repetitions is $O\left(MN_{\mathrm{pass}}R_{\mathrm{avg}}(N_c+N_l)C_{\mathrm{eval}}\right)$ . In contrast, exhaustive antenna selection requires evaluating $\binom{M_{\mathrm{grid}}}{M}$ possible antenna configurations, resulting in complexity $O\left( \binom{M_{\mathrm{grid}}}{M}C_{\mathrm{eval}}\right)$. Hence, the proposed hierarchical search provides a substantial complexity reduction compared with exhaustive optimization while maintaining near-optimal performance.

\section{Numerical Results}

\begin{table}[t!]
\centering
\caption{Simulation Parameters}
\begin{tabular}{l|l||l|l}
\hline
\textbf{Parameter} & \textbf{Value} & \textbf{Parameter} & \textbf{Value}\\
\hline
Base station height & $4$ m & Transmit power of BS & $KP_{\mathrm{ul}}$\\
\hline
Number of users & $10$ & Antennas at BS & $16$\\
\hline
User height & $1.25$ m & Carrier frequency & $3$ GHz\\
\hline
Bandwidth & $100$ MHz & Noise power & $-84$ dBm$\!\!\!$\\
\hline
\end{tabular}
\label{tab:sim_parameters}
\end{table}

We consider an antenna array with a 31-by-31 grid of 961 candidate positions, separated by a distance of $\frac{\lambda}{2}$. In addition to MA, traditional fixed BS schemes are also considered.

The overall benchmark schemes are:

\begin{itemize}

    \item \textbf{MA-Perfect CSI}: The final geometry of BS produced by the proposed optimization, evaluated with perfect CSI; this isolates the rate loss attributable specifically to pilot-based CSI acquisition.
    
    \item \textbf{Proposed MA}: The BS array with antenna positions optimized over $ A_{\rm grid}$ via Algorithm 1, evaluated under practical pilot-based codebook CSI.
     
    \item \textbf{Sparse UPA}: A fixed regular planar array with an inter-element spacing  of $5\lambda$ over $15\lambda \times 15\lambda$ aperture.

    \item \textbf{Staggered UPA}: A fixed irregular array with row-wise offset elements, occupying the same $15\lambda \times 15\lambda$ aperture as the Sparse UPA.
    
    \item \textbf{Compact UPA }: A conventional fixed planar array with a $\lambda/2$-element spacing.
    
\end{itemize}

\subsection{Oversampling effect}

\begin{figure}[t!]
        \centering         {\includegraphics[width=0.5\textwidth]{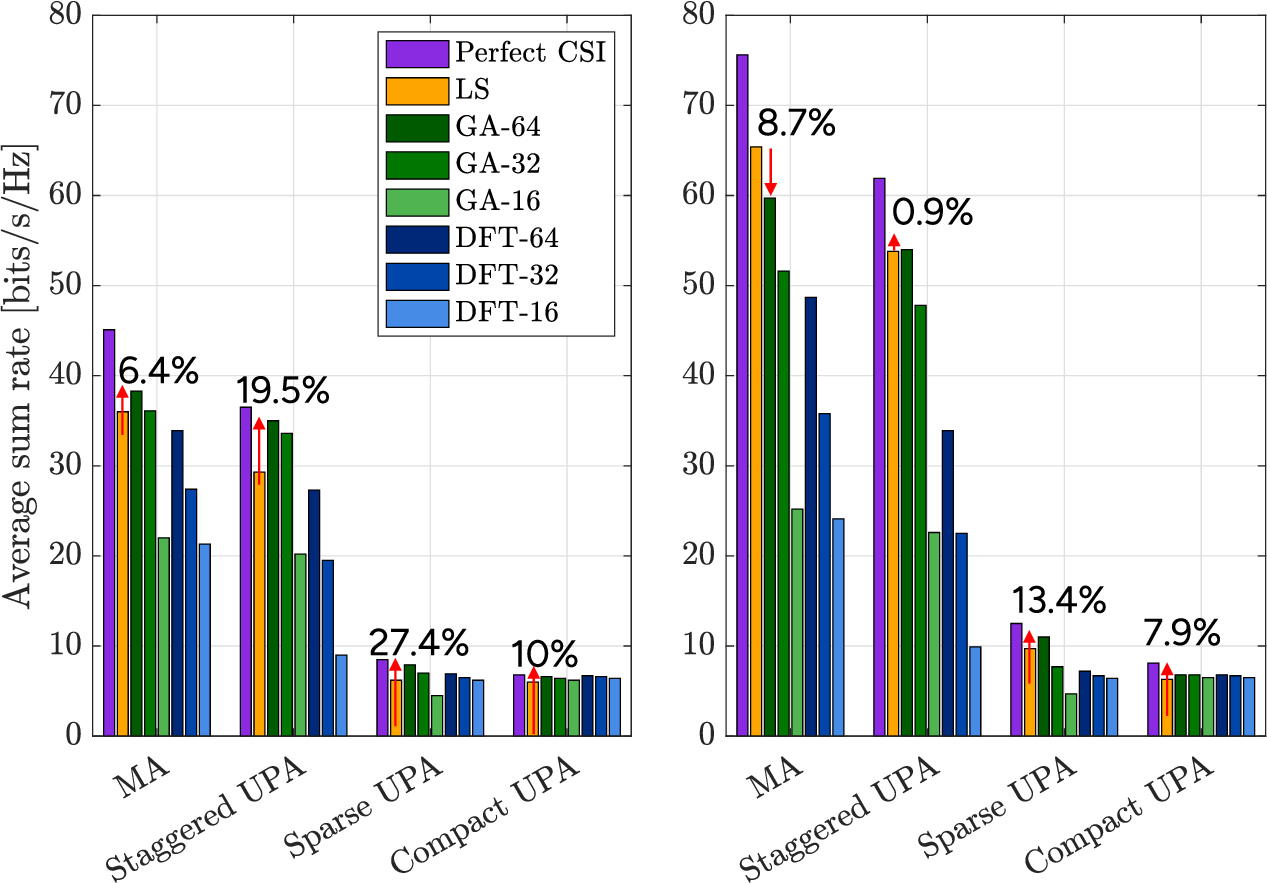}}
        \caption{Average achievable sum rate vs. number of codewords, for $P_{\mathrm{ul}}=0.01$W, $P_{\mathrm{BS}}=0.1$W (left) and $P_{\mathrm{ul}}=0.1$W, $P_{\mathrm{BS}}=1$W(right)}
\label{figure_oversampling}  \vspace{-2mm}
\end{figure}

We consider codebooks with spatial resolutions $G=\{16,32,64\}$ ($G^2=\{256,1024,4096\}$ steering vectors), under two pilot powers: $P_{\mathrm{ul}} \in\{0.01,0.1\}$W (with $P_{\mathrm{BS}}=10P_{\mathrm{ul}}, $Table~\ref{tab:sim_parameters}). 
Fig.~\ref{figure_oversampling} shows that increasing codebook resolution steadily improves the sum rate by reducing beam quantization error, though gains saturate at higher resolutions. The proposed geometry-aware (GA) codebook outperforms DFT since its steering vectors are matched to the optimized antenna geometry rather than to a virtual uniform array: GA-32 already exceeds oversampled DFT-64 by $6.5\%$ and $5.9\%$ at low and high pilot power, respectively, despite using a $4 \times$ smaller codebook. Comparing GA to LS reveals a pilot-power-dependent crossover: at low pilot power, GA-64 outperforms LS by $6.4\%$ as the codebook's structure regularizes the noisy per-antenna estimates; at high pilot power, LS instead exceeds GA-64 by $9.5\%$ since the abundant SNR lets the unquantized LS estimate resolve angular detail beyond the codebook's resolution. This crossover motivates focusing on the low-pilot-power regime for the remaining analysis, as it is the setting where geometry-aware CSI acquisition provides its clearest advantage over both DFT and LS-based alternatives.
\begin{figure}[t!]
         \centering         {\includegraphics[width=0.45\textwidth]
         {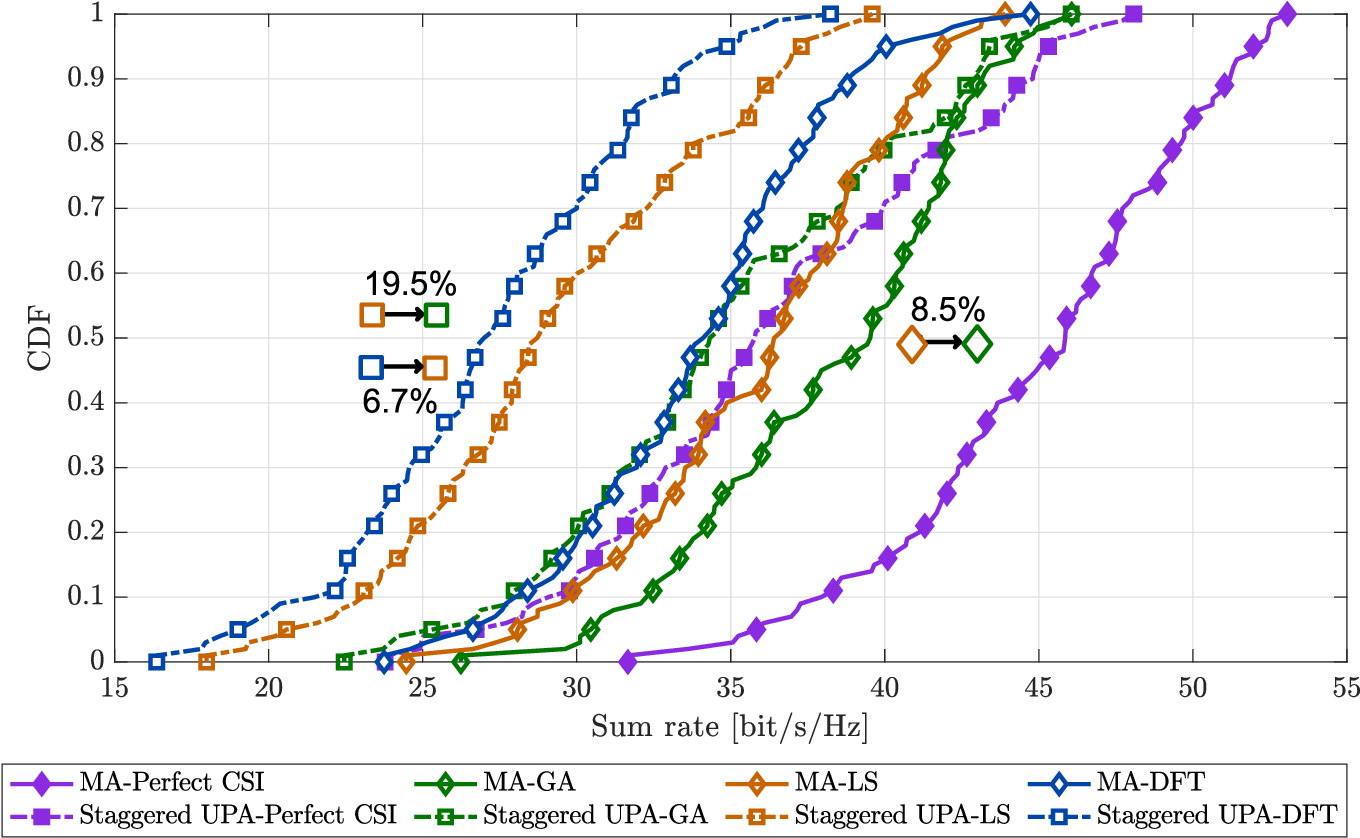}}
        \caption{CDF of achievable sum rate at pilot power ($P_{\mathrm{ul}}=0.01$W) under perfect CSI and pilot-based CSI acquisition (LS, DFT-64, GA-64), across MA and Staggered UPA.}
\label{figure_cdf}  \vspace{-2mm}
\end{figure}

Fig.~\ref{figure_cdf} compares the CDFs of the achievable sum rate at low pilot power for MA and Staggered UPA, with GA and DFT both using $64^2$ beams. For the optimized MA array, GA produces an $8.5\%$ median sum-rate gain over LS, indicating that the codebook's geometry-matched structure remains beneficial even relative to the (unquantized) least-squares estimate at this pilot power. For the Staggered UPA, the ordering is DFT$<$LS$<$GA, where LS improves on DFT-based CSI by $6.7\%$, and GA improves on LS by a further $19.5\%$ at the median, reflecting the compounding effect of first removing quantization mismatch (DFT$\rightarrow$LS) and then exploiting geometry structure in the estimate itself (LS$\rightarrow$GA). For the Sparse and Compact UPAs (omitted from the figure for clarity), the CDFs of all CSI schemes nearly coincide at low sum rates, far below the MA-Perfect CSI curve, so the rate is largely insensitive to the CSI acquisition method. It is instead limited by the array geometry itself: grating lobes for the Sparse UPA, and the limited angular resolution of the small physical aperture for the Compact UPA.
MA-Perfect CSI upper-bounds all pilot-based schemes, isolating the rate loss specifically due to CSI acquisition rather than to the optimized geometry itself.

\subsection{Antenna Displacement Analysis}
\begin{figure}[t!]
        \centering         {\includegraphics[width=0.5\textwidth]
{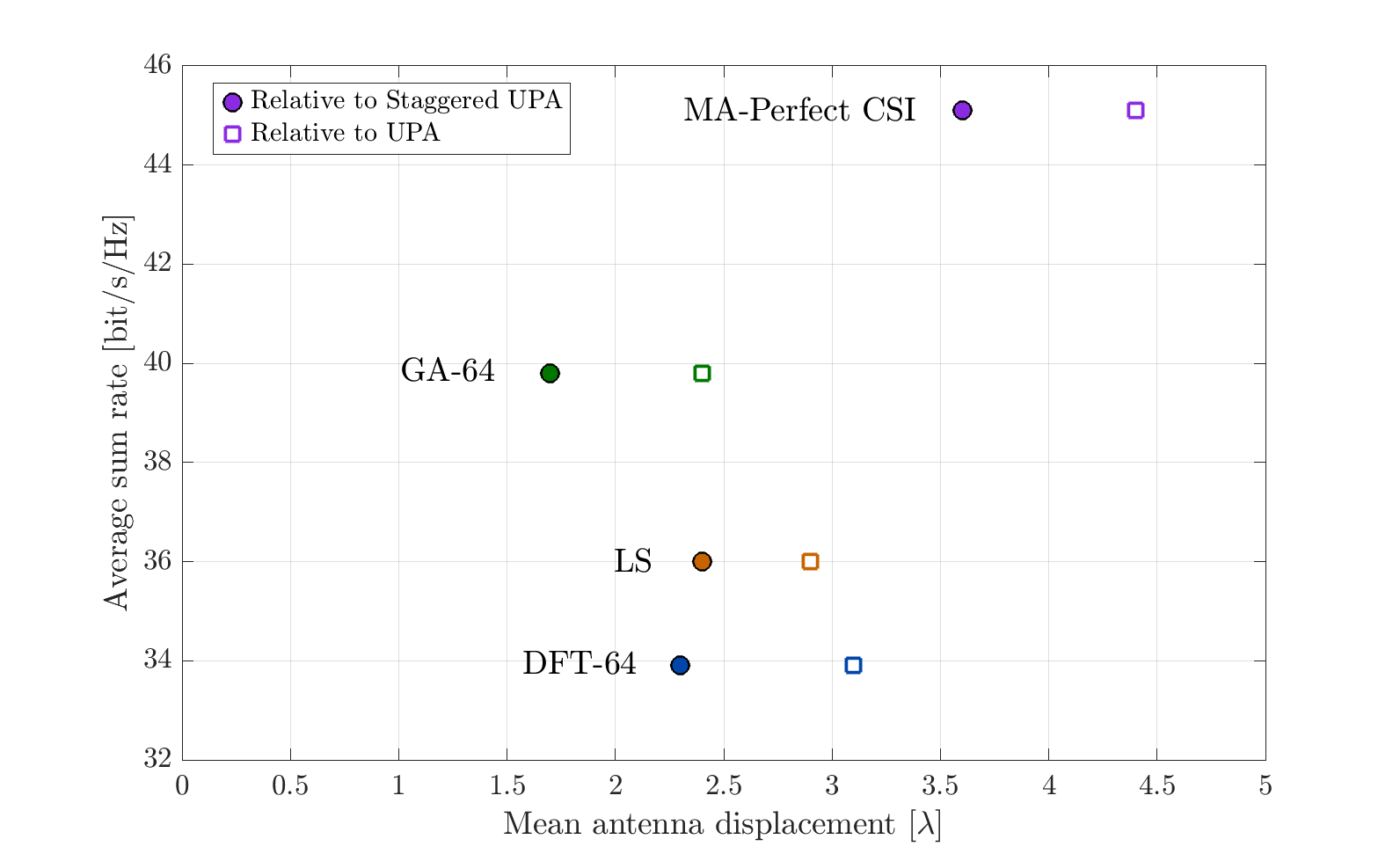}}
        \caption{Mean antenna displacement vs. mean sum rate for Perfect CSI, LS, DFT-64, and GA-64, relative to reference ULA and UPA geometries.}
\label{figure_displacement}  \vspace{-2mm}
\end{figure}

To quantify how far the optimized MA layouts deviate from conventional fixed arrays, we measure the mean per-antenna displacement relative to both staggered UPA and Sparse UPA. Since antenna labels are arbitrary after optimization, we apply Hungarian (bijective) matching between the $M$ optimized and reference positions and average the matched distances over the $N_{\mathrm{MC}}$ Monte Carlo trials, normalized by the wavelength:
\begin{equation}
\bar{\Delta}=\frac{1}{MN_{\mathrm{MC}}}\sum_{n=1}^{N_{\mathrm{MC}}}\sum_{m=1}^{M}\frac{\left\|\mathbf{a}_{m,n}^{\mathrm{opt}}-\mathbf{a}_{m}^{\mathrm{ref}}\right\|_2}{\lambda}.
\end{equation}
Fig.~\ref{figure_displacement} plots the mean sum rate against $\bar{\Delta}$ for MA-Perfect CSI, LS, DFT-64, and GA-64, each measured against both references. GA-64 attains the smallest displacement from either reference ($\approx1.7 \lambda$ from Staggered UPA, $\approx 2.4 \lambda$ from UPA) while delivering the second-highest sum rate, tracking MA-Perfect CSI bound. DFT-64 and LS require comparable or larger displacements for lower rates, and unconstrained MA-Perfect CSI needs the largest adjustment ($\approx3.6-4.4 \lambda$) to reach its rate. This indicates that geometry-matched CSI acquisition lets the optimizer reach high-rate layouts that stay close to a conventional array, reducing the positioning accuracy and movement range demanded of MA hardware.

\begin{figure}[t!]
        \centering         {\includegraphics[width=0.45\textwidth]
        {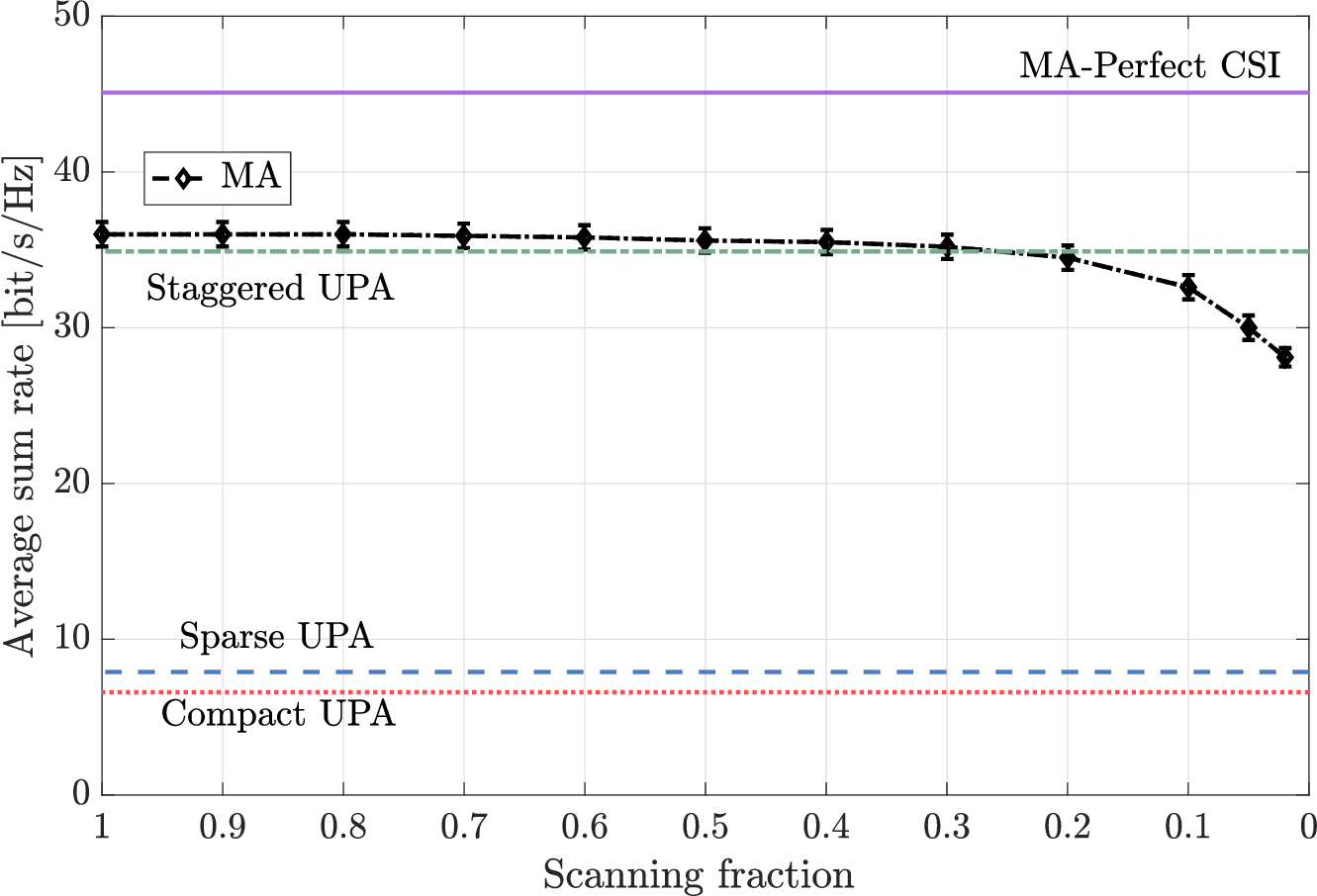}}
        \caption{Achievable sum rate vs. scanning fraction for the proposed GA scheme, across four array geometries.}
\label{figure_scanning_fraction} 
\end{figure}

\subsection{Impact of Partial Spatial Scanning}
The preceding results assume the full available spatial region is scanned when acquiring geometry-aware CSI. We now examine whether pilot overhead can be reduced by scanning only a fraction of the candidate region, defined as the ratio between the number of scanned antennas and the total candidate antenna grid available for MA optimization, and evaluate the resulting sum rate as this fraction varies, using random antenna selection.

Fig.~\ref{figure_scanning_fraction} shows that the sum rate increases with scanning fraction, as a larger scanned region yields richer spatial channel observations and thus more accurate geometry-aware CSI. In particular, MA-GA saturates well before full scanning is required, with performance remaining within 2.7\% of the full-scan value down to a scanning fraction of $\approx 30\%$ and only degrading noticeably below $\approx 20\%$, where it also drops below the Staggered UPA-CB baseline.  
This indicates that the scanning region itself can be treated as a design variable: reducing it lowers the number of spatial observations required for CSI acquisition at the cost of some achievable rate, offering a direct handle on the overhead–performance tradeoff. Rather than requiring the full spatial region to be scanned, the proposed GA framework can retain most of its rate gain while substantially reducing pilot overhead.

\section{Conclusion}
This paper studies the coupling between MA geometry optimization and practical CSI acquisition in multi-user MIMO systems. A discrete MA architecture is considered, in which antenna positions are selected from a finite grid and optimized via a hierarchical coordinate-descent search under codebook-based CSI acquisition. Monte Carlo simulations demonstrate that CSI codebook design strongly influences MA performance. Geometry-aware steering vector codebooks achieve higher sum rates by accurately matching optimized non-uniform geometries, whereas DFT-based codebooks suffer from increasing mismatch as the array departs from a uniform structure, resulting in a median performance gap exceeding $\approx 16\%$ for highly non-uniform layouts. We further show that the pilot overhead required for geometry-aware CSI acquisition can be substantially reduced: scanning only $\approx30\%$ of the candidate spatial region retains performance within $1.5-2\%$ of the full-scan value, offering a direct handle on the overhead–rate tradeoff. The displacement analysis additionally indicates that CSI acquisition strategy shapes the resulting optimized array structure, pointing to the need for joint geometry and codebook design. Adaptive scanning and user mobility are treated in~\cite{IrshadJournal}; future work includes joint optimization of antenna positions and codebook parameters, and multipath channels.

\bibliographystyle{IEEEtran}
\bibliography{references}

\end{document}